# Dark Exciton Dynamics in Rutile $TiO_2$

Jiamin Wang[1], Lei Gao[2], Hai I. Wang[3], Mischa Bonn[2], Ye Yang[1,4]

1. State Key Laboratory of Physical Chemistry of Solid Surfaces, College of Chemistry and Chemical Engineering, Xiamen University, Xiamen 361005, China.
2. Max Planck Institute for Polymer Research, Mainz, Germany.
3. Debye Institute for Nanomaterials Science, Utrecht University, Princetonplein 1, Utrecht 3584 CC, The Netherlands.
4. Department of Physics, Xiamen University, Xiamen 361005, China.

**Abstract:** Weakly bound dark excitons remain largely inaccessible because of their vanishing oscillator strength and substantial spectral overlap with the free-carrier continuum. Here we directly resolve dark exciton dynamics in rutile $TiO_2$ using time-resolved terahertz (THz) spectroscopy, which probes excitons through their electric-dipole-allowed intra-excitonic transitions. Following photoexcitation, the complex photoconductivity evolves from a predominantly Drude response to one featuring a Lorentz oscillator near 0.55 THz, assigned to the 1*s*-2*p* intra-excitonic transition, yielding in an exciton Rydberg energy of 3.1 meV. This spectral-weight transfer tracks the conversion of free carriers into excitons. Remarkably, even at 3 K, where the thermal energy is more than an order of magnitude smaller than the exciton binding energy, a substantial fraction of photoexcited carriers remains unbound. The measured exciton fractions fall well below thermodynamic equilibrium predictions, revealing the crucial role of nonequilibrium kinetics in governing the partitioning of photoexcited species between dark excitons and free carriers in rutile $TiO_2$.

Excitons, Coulomb-bound electron-hole pairs generated by photoexcitation, play a central role in light-matter interactions, energy conversion, and emergent quantum phenomena in semiconductors.[1-7] Their formation, recombination and transport govern the generation and flow of electronic excitations, underpinning a wide range of optoelectronic and quantum technologies.[1,8-10] Dark excitons, which are optically inaccessible due to spin, momentum, or symmetry restrictions, represent a particularly intriguing yet poorly explored class of quantum states.[11-13] Their weak coupling to light suppresses radiative decay and therefore give rise to long lifetimes, allowing dark excitons to accumulate, interact and couple strongly to their environment. These properties render dark excitons promising for exploring many-body quantum phenomena. Yet, the optical inactivity that gives dark excitons their unique properties also prevents conventional spectroscopic approaches from directly accessing their dynamic behaviors, such as formation, relaxation, dissociation, and recombination processes.[12,14]

Titanium dioxide ($TiO_2$), since its pioneering application in photocatalytic water splitting,[15] has become one of the most extensively studied materials for photocatalysis, photovoltaics and energy conversion. It also provides an intriguing platform for exploring dark excitons. The dark excitons in the two dominant crystalline polymorphs of $TiO_2$ (rutile and anatase) exhibit distinct behaviors. Anatase $TiO_2$ supports strongly bound excitons with polaronic character,[16-19] whereas rutile $TiO_2$ hosts weakly bound Wannier excitons,[20,21] in which insufficient exciton-phonon coupling prevents excitons from self-trapping.[19] Despite extensive spectroscopic and theoretical investigations of excitons in both polymorphs,[18,19,21-25] their nonequilibrium dynamics have received far less attention, with existing studies focused predominantly on anatase $TiO_2$.[16,26-28] Direct access to the dynamics of dark excitons in rutile $TiO_2$ remains lacking.

Directly detecting dark excitons in rutile $TiO_2$ is challenging for two primary fundamental reasons, their optical darkness and their small binding energy.[20-23] First, the extremely weak exciton oscillator strength (corresponding to an exciton absorption coefficient as low as 2 $cm^{-1}$)[21] causes the excitonic signatures to be hidden in conventional absorption or emission measurements. Second, the small exciton binding energy (~ 4 meV) places the excitonic states in proximity to the electron-hole continuum, obscuring their spectral response within the continuum free-carrier excitations.[21-23] Consequently, rutile $TiO_2$ lacks a readily accessible optical observable with which to track its dark-exciton dynamics. This leaves the fundamental questions regarding the dark exciton formation and dissociation mechanisms in rutile $TiO_2$ unresolved. Answering these questions is essential for establishing the microscopic role of dark excitons in energy conversion and for assessing their potential as long-lived quantum states for phenomena such as exciton condensation and quantum information.

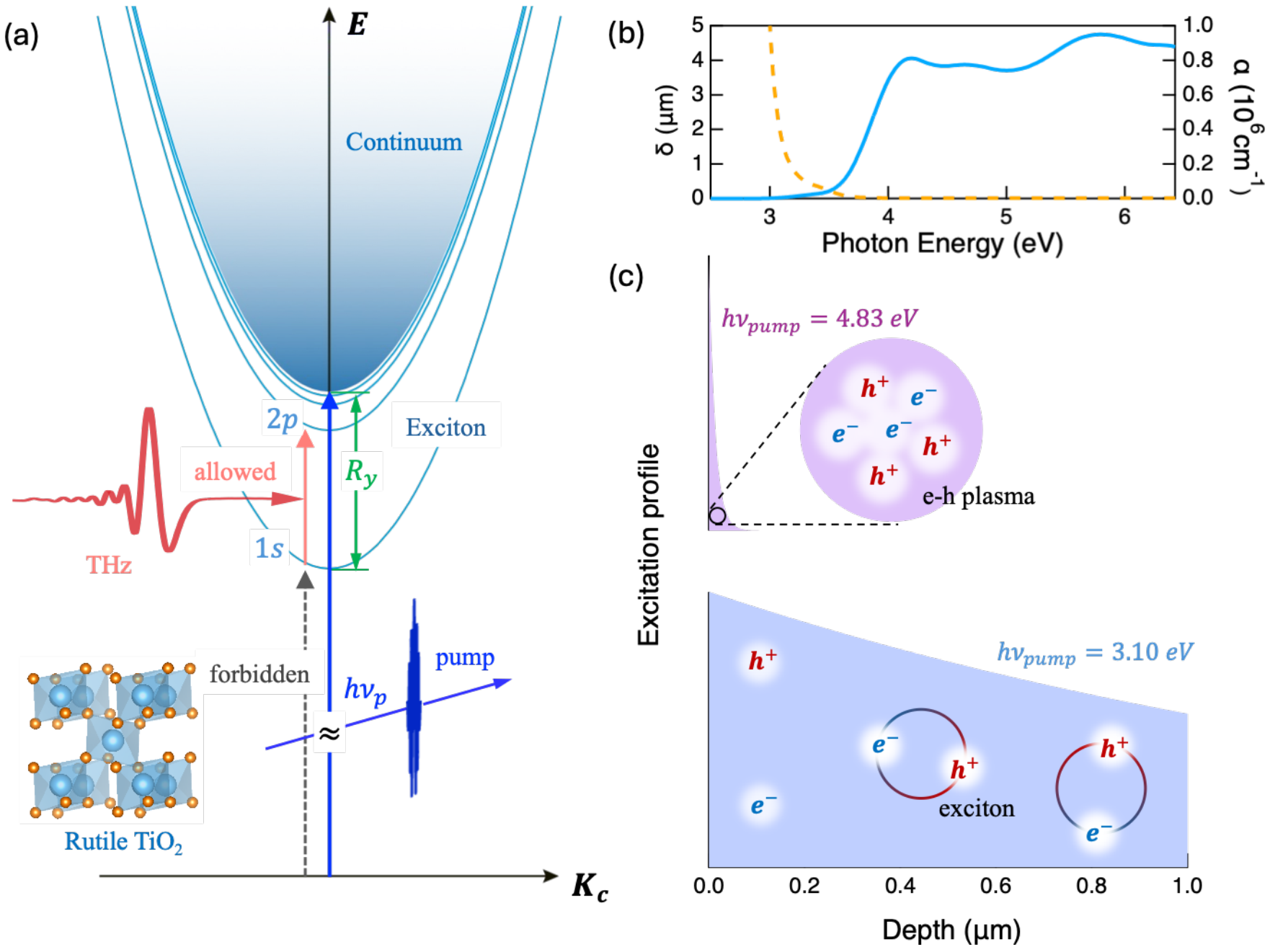

**Figure 1. Illustration of experimental strategy for resolving dark-excitons in rutile $TiO_2$.** (a) Schematic of bound excitonic states (cyan parabolic curves) and continuum states (cyan shading). The lowest interband exciton transition is forbidden (black dashed arrow), while intra-excitonic 1*s*-2*p* transition is allowed (red arrow). (b) Absorption coefficient $\alpha$ (cyan curve) and corresponding optical penetration depth $\delta$ (orange curve) of the crystal obtained from ellipsometry. (c) Calculated initial carrier-density profiles for two indicated pump energies at equal incident fluence.

To overcome the challenges, we focus on the intra-excitonic transitions in the THz range. Under the parabolic approximation, the energy of a Wannier exciton exhibits a quadratic dispersion with a hydrogen-like Rydberg energy series (Fig. 1a), expressed as

$$E_X = E_g + \frac{(\hbar K_c)^2}{2M} - R_y \left(\frac{1}{n^2}\right) \qquad (1)$$

where $E_g$ is semiconductor bandgap gap, $\hbar$ is the reduced Planck constant, $K_c$ is exciton center-of-mass wave vector, $M$ is the sum of electron and hole effective masses, $R_y$ is the exciton Rydberg constant (equals 1*s* exciton binding energy), and $n$ is the principal quantum number. The discrete excitonic states reside within the gap between the ground state and the electron-hole continuum band. In rutile $TiO_2$, the optical transition from ground state to 1*s* state is strictly electric-dipole forbidden,[21-23] rendering the 1*s* exciton optically dark. In contrast, the internal excitonic transitions, such as 1*s*-2*p* transition, can be electric-dipole allowed. The 1*s*-2*p* energy gap is approximately 3 meV,[21,23] placing this transition in the terahertz (THz) range. THz spectroscopy can therefore directly probe excitons through their internal structure, bypassing the weak interband oscillator strength, and provide a quantitative measure of excitons. Moreover, in contrast to interband optical transitions, intra-excitonic transitions are not restricted to $K_c \approx 0$, enabling access to exciton states over a much broader range of momentum space.

Direct resonant generation of excitons in rutile $TiO_2$ is impractical because of the vanishingly weak oscillator strength. Instead, we generate free electrons and holes by above-bandgap optical excitation ($h\nu > E_g$) and follow their subsequent evolution into excitons. However, the weakly bound excitons with large Bohr radii are susceptible to a Mott transition into a conducting electron-hole plasma even at a relatively low density.[16,29-31] Successful observation of exciton formation therefore requires a regime that simultaneously maintains a sufficiently low carrier density to avoid the Mott transition and a sufficiently large total carrier population to generate detectable signals. We achieve this balance by exciting the crystal near the band edge where the forbidden nature of the interband transition leads to a small absorption coefficient and a correspondingly large penetration depth (Fig. 1b). Compared with deeper-ultraviolet excitation ($h\nu$=4.83 eV), the photocarriers generated by a pump with photon energy slightly above band edge ($h\nu$=3.10 eV) are distributed over a much larger volume, substantially reducing the carrier density while preserving the total number of photocarriers (Fig. 1c).

In this study, exciton dynamics in a rutile (001)-oriented $TiO_2$ single crystal was investigated using time-resolved THz spectroscopy with pump photon energy of 3.10 eV. The THz probe was generated by optical rectification in a ZnTe crystal and detected in the time domain via electro-optic sampling in a second ZnTe crystal. Details of the THz measurement are provided in the Supplemental Material. The transmitted THz electric field is denoted as $E(t')$, where $t'$ is the delay between THz generation and detection pulses. The peak value of $E(t')$ was around 4 $kV \cdot cm^{-1}$. The pump-induced change in $E(t')$ was denoted as $\Delta E(t';t)$, where $t$ is the delay between the optical pump and THz probe. The corresponding frequency-dependent complex conductivity change, $\Delta\tilde{\sigma}(\omega)$, is obtained from Fourier transforms of $\Delta E(t';t)$ and $E(t')$. The real and imaginary part of $\Delta\tilde{\sigma}$ are denoted as $\Delta\sigma_1$ and $\Delta\sigma_2$, respectively.

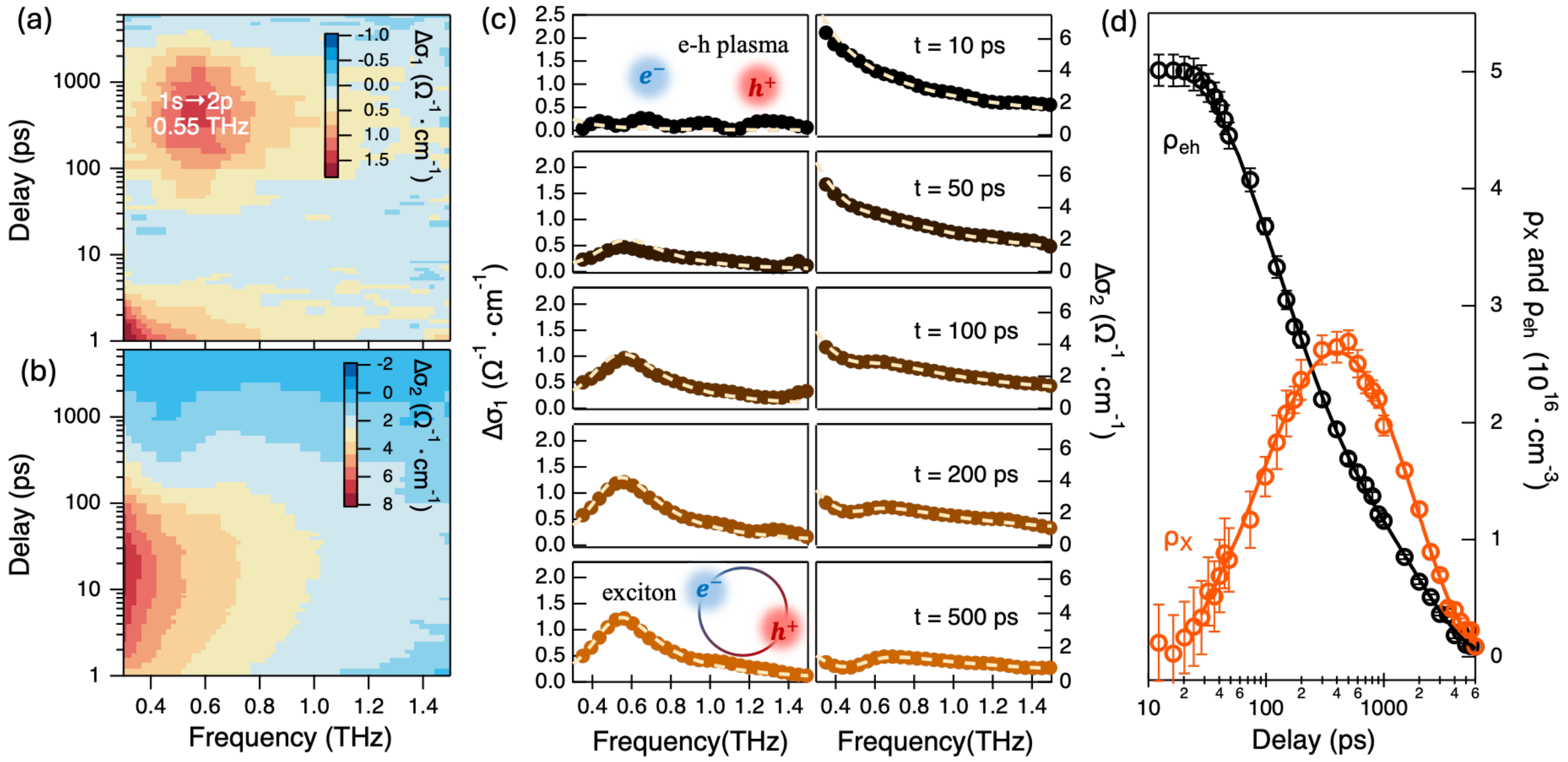

**Figure 2. THz conductivities of excitons and free carriers in $TiO_2$.** Time-resolved (a) real and (b) imaginary photoconductivity measured at 3 K. The vertical and horizontal axes correspond to the THz frequency and the pump-probe delay. The magnitude of the photoconductivity is indicated by the color scale bar. (c) Snapshots of photoconductivity at indicated pump-probe delays. The dashed curves represent the fitting model. (d) Kinetics of the effective-mass-normalized exciton and free-carrier densities extracted from the delay-dependent photoconductivity. Solid curves represent the fitting model.

To track the temporal evolution of photoexcited species, $\Delta\tilde{\sigma}(\omega)$ was recorded at different delays, with measurement performed at 3 K to minimize thermal ionization of the excitons. The incident pump fluence was adjusted as 6.2 $\mu J \cdot cm^{-2}$, and the corresponding spatially averaged photocarrier density was approximately $4.6 \times 10^{16}$ $cm^{-3}$. The temporal evolutions of $\Delta\sigma_1$ and $\Delta\sigma_2$ is displayed in Fig. 2a and 2b, respectively. Immediately after optical excitation, $\Delta\sigma_1$ exhibits finite low-frequency signals that decays rapidly within approximately 10 ps, accompanied by an increase in $\Delta\sigma_2$ (Fig. S1a). According to the Drude model, this early-time evolution reflects a decrease in carrier-phonon scattering rate (Fig. S1b), which is likely associated with the hot carrier relaxation. Because the pump photon energy exceeds $E_g$ by approximately 100 meV, the photogenerated carriers are initially created with excess kinetic energy, i.e., hot carriers. At a low temperature (e.g., 3 K), where acoustic phonons constitute the dominant scattering channel, the carrier-phonon scattering rate increases with carrier kinetic energy.[32] As a result of relaxation, the electron kinetic energy and consequently the scattering rate decrease, accounting for the observed initial temporal evolution of the complex photoconductivity before 10 ps. After this initial relaxation, $\Delta\sigma_1$ vanishes in the probe frequency window, while $\Delta\sigma_2$ follows a $1/\omega$ dependence. This photoconductivity feature is consistent with the Drude model with a very low carrier-phonon scattering rate.

Following the hot carrier relaxation, a pronounced peak gradually develops in $\Delta\sigma_1$ at around 0.55 THz in the subsequent several hundred picoseconds. Concurrently, a dispersive feature emerges atop the Drude background in $\Delta\sigma_2$. Together, these features resemble a Lorentz oscillator, characteristic of a resonant response from a bound excitation.[29,33-38] Importantly, the center of the peak in $\Delta\sigma_1$ is consistent with the transition energy between 1*s* and 2*p* excitonic levels in rutile $TiO_2$ determined from absorption spectra measurement.[20,21] We therefore attribute the peak in $\Delta\sigma_1$ to resonant absorption corresponding to the 1*s*-2*p* intra-excitonic transition, with the dispersive feature in $\Delta\sigma_2$ representing its Kramers-Kronig counterpart. According to Eq. 1, we can derive $R_y \approx 3.1$ meV from the 1*s*-2*p* energy gap, in line with the previously reported values (~ 4 meV).[20,21] In contrast, at elevated temperatures (e.g., $T > 30$ K) the Lorentz oscillator is no longer resolved (Fig. S2), consistent with thermally enhanced exciton ionization.[27] To examine the stability of excitons at high carrier densities, we performed additional THz measurements using deeper-ultraviolet excitation ($h\nu$ = 4.83 eV). Compared with the near-band-edge excitation, the shorter penetration depth of this pump generates much higher carrier density at the same fluence (Fig. 1c). At a carrier density exceeding the estimated Mott criterion, the Lorentz oscillator near 0.55 THz disappears, leaving a predominantly Drude response, and it re-emerges after a substantial decay of free-carrier population (Fig. S3). This observation is consistent with the exciton Mott transition behavior that screening and many-body interactions destabilize insulating excitons in favor of an electron-hole plasma.[16,29,31,37] Note that the THz probe itself can induce a slight reduction in the apparent exciton response due likely to field-induced exciton ionization (Fig. S4). Nevertheless, this probe-induced effect is small and does not affect the measured exciton kinetics.

A series of conductivity snapshots at increasing delays (Fig. 2c) clearly reveals the spectral weight transfer from the Drude component to the Lorentz oscillator. The concurrent decrease in the Drude response and emergence of the excitonic resonance reflects the conversion from free carriers into excitons. The free-carrier photoconductivity is described by the Drude model, including contributions of both electrons and holes,[35]

$$\Delta\tilde{\sigma}_{eh}(\omega) = \frac{N_{eh}e^2}{\mu m_0}\frac{1}{\tau^{-1} - i\omega} \qquad (2)$$

where $N_{eh}$ is the electron or hole density, $e$ is the elementary charge, $m_0$ is the electron mass, $\mu$ is the reduced effective mass ($\mu^{-1} = 1/m_e^* + 1/m_h^*$, where $m_e^*$ and $m_h^*$ are the effective masses of the electron and hole, respectively), and $\tau^{-1}$ is the scattering rate constant these carriers. $\Delta\tilde{\sigma}$ at 10 ps can be well fit by Eq. 2, which yields a negligibly small $\tau^{-1}$ ($\tau^{-1} \ll \omega$). This indicates that carriers undergo little momentum-relaxing scattering during a THz field cycle. In this low-scattering limit, the Drude response is governed primarily by $N_{eh}$ rather than by $\tau^{-1}$. Accordingly, changes in Drude spectral weight reflect variation of the free-carrier density. The temperature-dependent Drude response shows that $\tau^{-1}$ remains below our detection limit up to approximately 30 K at low carrier densities. As temperature is further raised, $\tau^{-1}$ becomes resolvable and monotonically increases with temperature (Fig. S5), consistent with enhanced carrier-phonon scattering.

The exciton resonance ($\Delta\tilde{\sigma}_X$) is captured by a Lorentzian term,[33-35]

$$\Delta\tilde{\sigma}_X(\omega) = \frac{fN_Xe^2}{\mu m_0}\frac{i\omega}{\omega^2 - \omega_0^2 + i\omega\Gamma} \qquad (3)$$

where $N_X$ is the exciton density, $f$ is the dimensionless 1*s*-2*p* oscillator strength for a hydrogenic exciton ($f \approx 0.416$), $\omega_0$ is the resonant angular frequency, and $\Gamma$ is the damping rate (phenomenological exciton linewidth). In contrast to $\Delta\tilde{\sigma}_{eh}(\omega)$, $\Delta\tilde{\sigma}_X(\omega)$ vanishes at zero frequency, reflecting the insulating character of the excitons. The conductivity snapshots at longer delays contain both the Lorentz oscillator and the Drude background, indicative of the coexistence of free holes and excitons, which can be accurately reproduced by $\Delta\tilde{\sigma}_{eh} + \Delta\tilde{\sigma}_X$ (dash curves, Fig. 3c). The fitting parameters are tabulated in Table S1.

Because reported values of $m_h^*$ and $m_e^*$ in rutile $TiO_2$ differ substantially,[19-21,24,25,39-41] we extract the effective-mass-normalized densities for free carriers and excitons, $\rho_{eh} = N_{eh}/\mu$ and $\rho_X = N_X/\mu$, respectively, from the photoconductivity fits. These quantities ($\rho_{eh}$ and $\rho_X$) track the temporal evolution of free-carrier and exciton populations, respectively (Fig. 2d). The $\rho_{eh}$ kinetics exhibits a biphasic decay, with a fast component lasting several hundred picoseconds followed by a slower decay extending over several nanoseconds. The growth of $\rho_X$ mirrors the fast decay of $\rho_{eh}$, consistent with the formation of excitons from free carriers. The $\rho_X$ kinetics reaches maximum at approximately 0.5 ns, where $\rho_{eh}$ decays to 40% of its initial value. The exciton maximum marks a kinetic balance point at which exciton formation is offset by dissociation. Beyond the maximum, $\rho_X$ decays together with $\rho_{eh}$ on similar timescales, coinciding with the trap state formation independently detected by the transient-absorption spectroscopy (Fig. S6). Trapped carriers are localized and do not contribute to the photoconductivity.

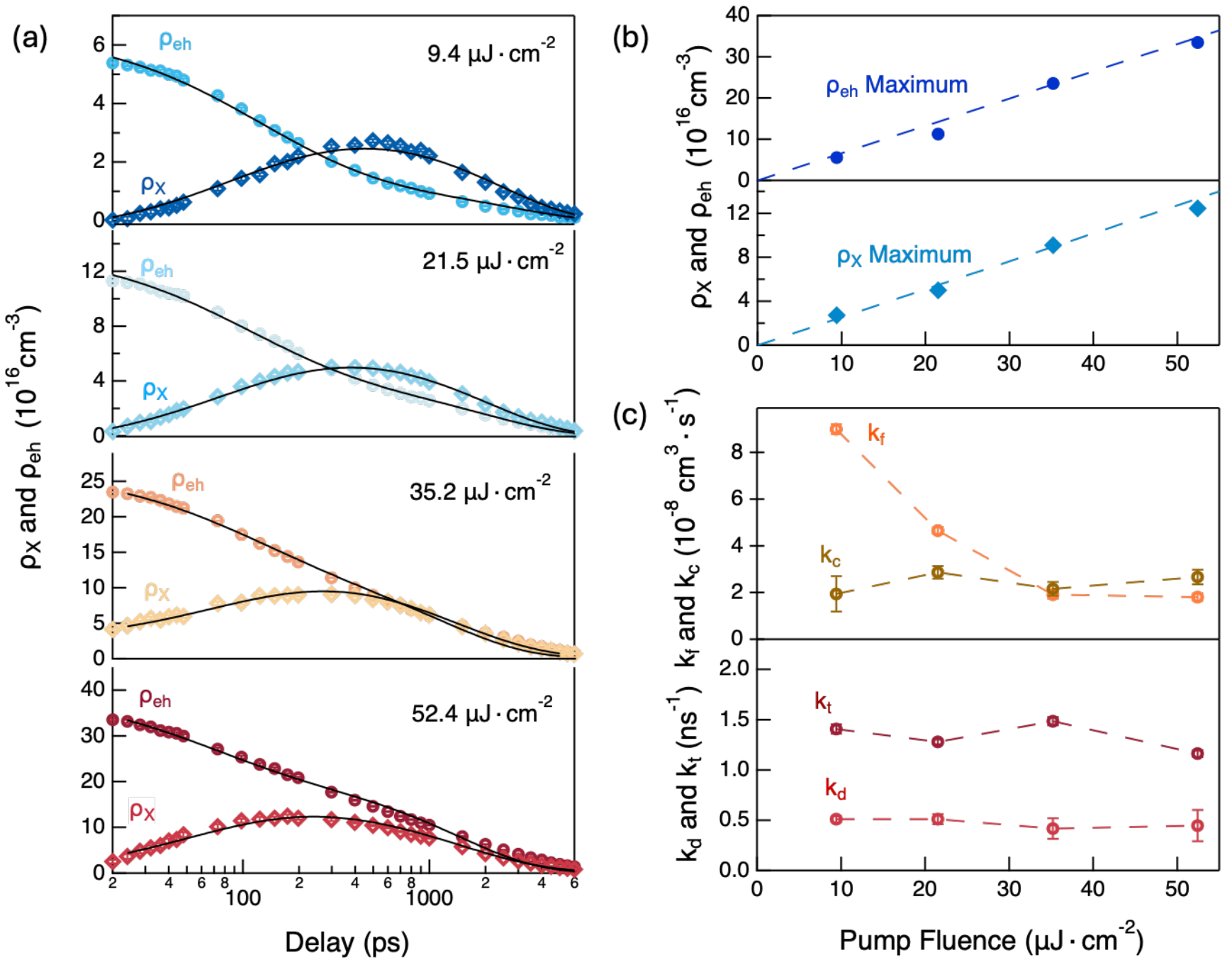

**Figure 3. Pump-fluence dependence of free-carrier and exciton responses in $TiO_2$.** (a) Kinetics of the effective-mass-normalized exciton ($\rho_X$) and free-carrier ($\rho_{eh}$) densities extracted from delay-dependent photoconductivities at indicated pump fluences. Solid curves represent fits to the coupled kinetic model. (b) Pump-fluence dependence of the maxima of $\rho_X$ and $\rho_{eh}$. Dashed curves represent linear fits. (c) Pump-fluence dependence of the fitted rate coefficients. Error bars represent fitting uncertainties.

To gain microscopic mechanisms governing exciton formation and dissociation, we performed pump-fluence dependent measurements and extracted the $\rho_{eh}$ and $\rho_X$ kinetics at each pump fluence (Fig. 3a). The maximum pump fluence used here remains well below the Mott-transition regime. At all fluences, the rapid decay of $\rho_{eh}$ is accompanied by the growth of $\rho_X$, consistent with conversion of free carriers into excitons. The initial $\rho_{eh}$ is proportional to pump fluence (Fig. 3b). In a simple bimolecular exciton formation picture with fluence independent rate coefficients, the exciton population would be expected to grow steeper than linearly with pump fluence (or the initial free-carrier density). Instead, the measured maximum $\rho_X$ increases linearly with fluence (Fig. 3b). Although this scaling alone does not identify a unique dissociation mechanism, it does motivate explicit consideration of carrier-density-dependent dissociation.

To quantitatively describe $\rho_{eh}$ and $\rho_X$ kinetics, we adopt a kinetic model that includes bimolecular exciton formation, first-order exciton dissociation (e.g., thermal ionization), carrier-collision-assisted exciton dissociation, and free-carrier trapping. In the collision-assisted dissociation channel, the dissociation rate is proportional to the product of exciton density and the free-carrier density. The free-carrier and exciton rate equations are given by,

$$\frac{d\rho_{eh}}{dt} = -k_f {\rho_{eh}}^2 + (k_d + k_c \rho_{eh})\rho_X - k_t \rho_{eh} \qquad (4)$$

$$\frac{d\rho_X}{dt} = k_f {\rho_{eh}}^2 - (k_d + k_c \rho_{eh})\rho_X \qquad (5)$$

where $k_f$ is the effective bimolecular exciton-formation coefficient, $k_d$ is the density-independent monomolecular exciton-dissociation coefficient, $k_c$ is the carrier-collision-assisted exciton dissociation coefficient, and $k_t$ are the free-carrier trapping rate constant. Thus, $k_c \rho_{eh}$ is the time-dependent first-order contribution to exciton dissociation from carrier collisions. At early delays, the exciton formation rate, $k_f {\rho_{eh}}^2$, exceeds the total dissociation rate, $(k_d + k_c \rho_{eh})\rho_X$, producing a net flux from free carriers to excitons. The exciton population peaks when this net flux vanishes. At longer delays, free-carrier trapping drains the free-carrier reservoir and thereby reduces the exciton population through the coupling terms. The observed dark-exciton lifetime is therefore dictated by both exciton dissociation and free-carrier trapping. Including a direct exciton-trapping term in the model yielded a very small fitted rate constant, and we thus omit this term from the minimal model. Intrinsic recombination channels are not included in the model because radiative interband recombination is forbidden, and phonon-assisted nonradiative recombination is strongly suppressed at 3 K and is expected to be inefficient.

The $\rho_{eh}$ and $\rho_X$ kinetics at different pump fluences were fitted simultaneously using the coupled rate equations. The model reproduces all the kinetic traces (solid curves, Fig. 3a). The fits show that $k_d$, $k_c$ and $k_t$ are nearly independent of pump fluence, whereas $k_f$ decreases remarkably as the fluence increases (Fig. 3c). This reduction in $k_f$ at higher fluence (or a higher carrier density) is probably due to the carrier-induced Coulomb screening that weakens the electron-hole attraction and thus suppresses exciton formation. At short delays, the larger free-carrier density sustains stronger collision-assisted dissociation, where $k_c\rho_{eh}$ exceeds $k_d$, indicating that the free-carrier collision makes a dominant contribution to the total exciton dissociation during this stage.

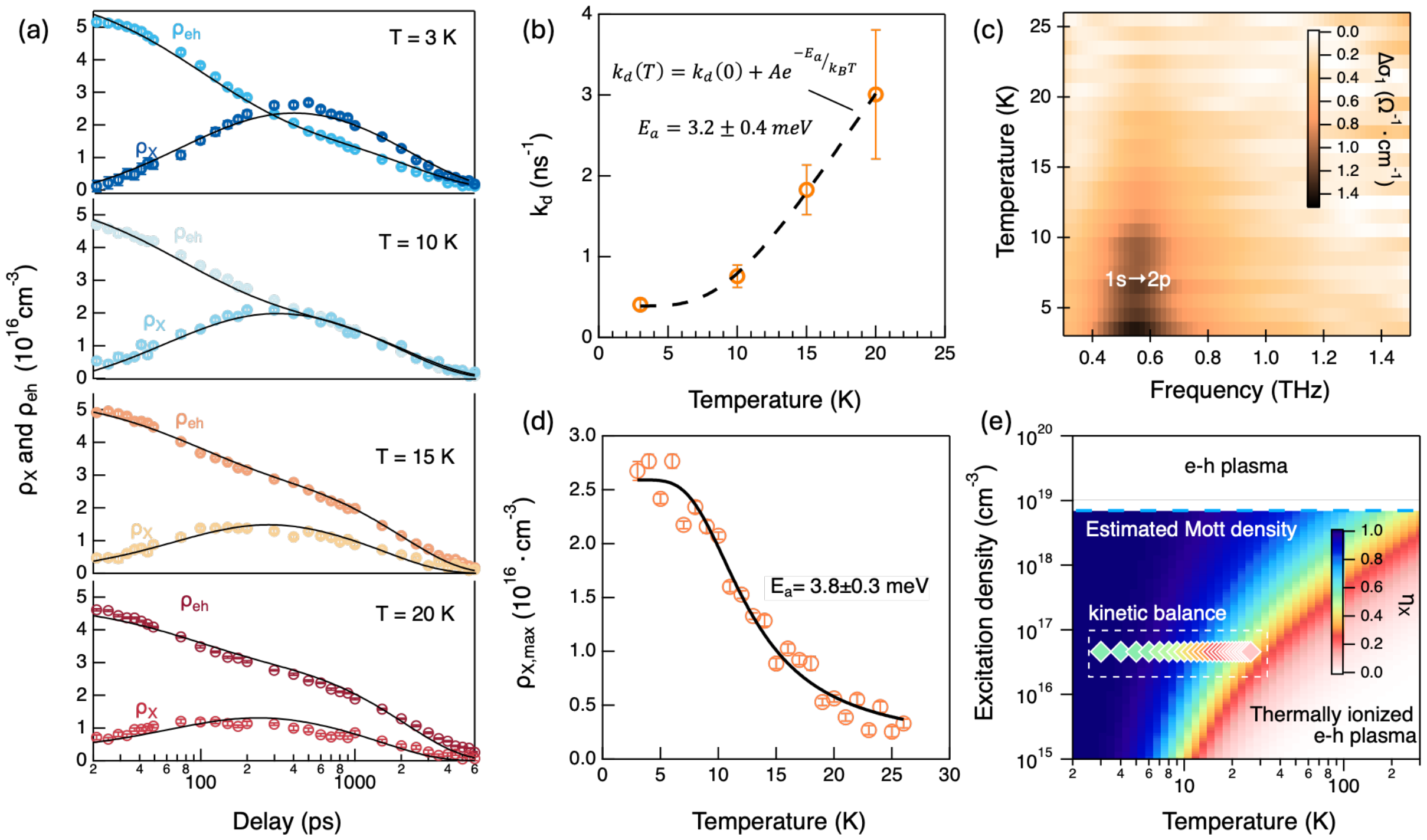

**Figure 4. Temperature dependence of exciton formation and dissociation.** (a) Kinetics of effective-mass-normalized free-carrier and exciton densities at the indicated temperatures. Solid curves represent the kinetic model (Eqs. 4 and 5). (b) Temperature dependence of the exciton dissociation rate. The dashed curve represents an Arrhenius fit. (c) Temperature dependent $\Delta\sigma_1$ spectra measured at the delay where exciton response attains its maximum. The vertical axis represents temperature, and the signal magnitude is indicated by the color scale. (d) The temperature dependence of maximum effective-mass-normalized exciton density. The solid curve

represents the phenomenological thermally activated exciton-dissociation model. (e) Diagram of exciton fraction ($\eta_X$) calculated from Saha equation as function of both temperature and excitation density. Symbols (filled diamonds) represent the experimental $\eta_X$ obtained from temperature-dependent measurements. The magnitude of $\eta_X$ is indicated by the color scale.

The interplay between excitons and free carriers was further investigated as a function of temperature. Figure 4a shows the temperature-dependent $\rho_{eh}$ and $\rho_X$ kinetics. At all temperatures, the photoexcitation initially produces a predominantly free-carrier population, which subsequently converts into excitons. This conversion is manifested by the $\rho_X$ growth accompanied by the rapid decay of $\rho_{eh}$ at early delays. The initial free-carrier density is independent of temperature due to the fixed pump flux, while the $\rho_X$ maximum decreases with increasing temperature. The $\rho_{eh}$ and $\rho_X$ kinetics at each temperature can be well described by the coupled rate equations (solid curves, Fig. 4a), yielding the temperature-dependent $k_f$ and $k_d$. The fitted $k_f$ is nearly independent of temperature (Fig. S7), whereas $k_d$ exhibits an approximately Arrhenius-like temperature dependence (Fig. 4b). An Arrhenius fit to $k_d(T)$ yields an activation energy of $3.2 \pm 0.4$ meV, comparable to the exciton Rydberg energy $R_y$ determined above. This agreement supports that the temperature dependence of $k_d$ arises from thermally activated exciton dissociation. Notably, $k_d(0)$ given by the fit remains appreciable, suggesting an additional nonthermal dissociation contribution that is not captured by the thermally activated process. The microscopic origin of this contribution remains to be established.

Fig. 4c shows $\Delta\sigma_1$ measured at the delay corresponding to the maximum excitonic response at each temperature. The exciton resonance progressively weakens with increasing temperature and becomes unresolvable above approximately 26 K. Fits to these spectra yield the maximum effective-mass-normalized exciton density, $\rho_{X,max}$, at each temperature, which falls rapidly with increasing temperature (Fig. 4d). This temperature dependence can be phenomenologically described by a thermally activated model,

$$\rho_{X,max}(T) = \frac{\rho_{X,max}(0)}{1 + ce^{-E_a/k_BT}} \qquad (6)$$

where $\rho_{X,max}(0)$ is the low-temperature limit of $\rho_{X,max}$, $c$ characterizes the competition between dissociation and formation, $E_a$ is the effective activation energy, $k_B$ is the Boltzmann constant.

The fit gives $E_a = 3.8 \pm 0.3$ meV. Notably, this value is close to the activation energy extracted independently from the temperature dependence of $k_d$ . Their agreement confirms the interpretation that thermal dissociation of the weakly bound excitons is responsible for the reduction of the excitonic response at elevated temperatures.

The partitioning of photoexcited electron-hole pairs between bound excitons and unbound charge carriers is governed by both temperature and carrier density. In the dilute regime, the equilibrium exciton fraction ($\eta_X$) can be described within the framework of the Saha equation, which accounts for the competition between exciton binding and the entropy of unbound charge carriers. At elevated carrier densities, however, carrier-induced screening and many-body interactions destabilize excitons, eventually leading to a crossover to an electron-hole plasma. Combining the Saha equilibrium prediction with the estimated Mott density allows us to construct an exciton-plasma crossover diagram for rutile $TiO_2$ (Fig. 4e). Superimposed on this diagram are the experimentally determined $\eta_X$ at kinetic balance (filled diamonds, Fig. 4e), which is also plotted against temperature in Fig. S8. At each investigated temperature, the experimental $\eta_X$ is considerably smaller than the equilibrium value predicted at the corresponding excitation density. This discrepancy further indicates that the kinetic balance between exciton formation and dissociation does not constitute thermodynamic equilibrium. These results highlight the crucial role of nonequilibrium kinetics, beyond the thermodynamic considerations of exciton binding and thermal ionization, in governing the partitioning of photoexcitations between excitons and free carriers in rutile $TiO_2$. Furthermore, the exciton-plasma crossover diagram, together with the experimentally revealed density dependence of exciton formation and dissociation, suggests that photoexcited species in rutile $TiO_2$ remain predominantly unbound at room temperature over a broad range of carrier densities. This behavior is in marked contrast to the strongly bound excitons reported in anatase $TiO_2$.[16-19]

In summary, we have investigated dark-exciton dynamics in rutile $TiO_2$ using time-resolved THz spectroscopy, leveraging the electric-dipole-allowed 1*s*-2*p* intra-excitonic transition as a direct probe. The emergence of a Lorentzian oscillator in the complex conductivity provides a spectroscopic signature of excitons. The spectral weight transfer from the Drude component to this Lorentzian oscillator tracks the conversion of free carriers into excitons. The temporal evolution of these responses is described by a coupled kinetic model incorporating bimolecular exciton formation, exciton dissociation and carrier trapping. Our results further reveal that the population of bound excitons in rutile $TiO_2$ is governed by the competition between exciton formation, dissociation and carrier trapping, even at temperatures far below the exciton binding energy expressed in thermal units. These findings establish the crucial role of nonequilibrium kinetics in determining the nature of photoexcitations in this important material.

**Acknowledgement.** Y.Y. acknowledges the National Natural Science Foundation of China under Grant Nos. 22473093 and 22461160285.